%% file: main.tex
\documentclass[11pt,letterpaper]{article}
\usepackage[margin=1in]{geometry}
\usepackage{amsmath,amssymb,amsthm}
\usepackage[hidelinks]{hyperref}
\hypersetup{pdftitle={Classical Eavesdroppers Break Public-Key Encryption from Quantum Random Oracles}}
\input{macros}
\allowdisplaybreaks[2]

\title{\bfseries Classical Eavesdroppers Break Public-Key Encryption\\[2pt] from Quantum Random Oracles}

\author{Alexandru Cojocaru\thanks{University of Edinburgh. Email: a.cojocaru@ed.ac.uk}}
\date{}

\begin{document}
\maketitle

\begin{abstract}
We study key agreement in which Alice and Bob query a random oracle in superposition but communicate classically, and quantum public-key encryption with classical keys, both with imperfect completeness. The oracle is either a random function or a random permutation with forward queries only. We show that every two-message protocol in which Alice keeps classical memory between her two rounds is broken by an eavesdropper who, for every $\delta>0$, makes polynomially many classical queries and guesses Bob's key with error at most $\varepsilon+\delta$, where $\varepsilon$ is the probability that the honest keys disagree. Consequently, public-key encryption with classical keys is impossible in both models, with an attacker whose number of queries does not depend on the length of the keys. For quantum ciphertexts, the attacker also needs to make $O(T)$ quantum queries, where $T$ is the number of honest queries. We extend the attack to quantum memory that is close to a state that can be prepared with polynomially many queries from a classical description of polynomial length. This includes memory whose state has a non-negligible component that is a mixture of product states, registers of logarithmically many qubits with arbitrary entanglement, and states preparable from Alice's message by a polynomial-size quantum circuit that queries the oracle.

Our main tool is a classical simulation of quantum queries, based on the Aaronson--Ambainis theorem recently proved by Turturean, that works even when the oracle is conditioned on a transcript. Equipped with this tool, we show that polynomially many classical queries can make the oracle look uniform outside the queried points to every quantum algorithm with polynomially many queries, even when given Alice's message and memory as input. This in turn lets us carry over the attacks on classical protocols.
\end{abstract}

\begin{quote}\small
\textbf{Use of AI.} This work was carried out with help from the AI models Claude Opus 5.5 and ChatGPT-6 Astra, which contributed to developing the results and the proofs and to writing the paper. We have checked all proofs and take full responsibility for the content of this paper.
\end{quote}

\section{Introduction}\label{sec:intro}

We study key agreement in the setting where Alice and Bob may query an oracle in superposition but communicate only through public classical messages. This is the quantum computation, classical communication (QCCC) setting \cite{austrin2022impossibility,chung2024central}. We also study the consequences for quantum public-key encryption (QPKE). The oracle is either a uniformly random function with quantum query access (the QROM) or a uniformly random permutation that can be queried only in the forward direction, which we call the QRPM. We consider protocols with two messages and allow imperfect completeness: the honest keys may disagree with some probability $\varepsilon$.

\subsection{Main Results}
We show that a classical eavesdropper breaks such protocols when Alice's memory between her two stages is classical. It sees only the two messages, makes polynomially many classical queries, and its error exceeds the honest error $\varepsilon$ by an arbitrarily small $\delta$. A QPKE scheme with classical keys works like such a protocol, with the secret key as Alice's memory. So QPKE with classical keys is impossible in both oracle models, also with quantum ciphertexts. The attack also extends to some types of quantum memory, which we treat in Section~\ref{sec:quantum-memory}.

\begin{theorem}[Impossibility of key agreement with classical memory and of QPKE (informal)]\label{thm:intro-classical}
In the QROM and in the QRPM, the following hold for every $\delta>0$.
\begin{enumerate}
\item If Alice keeps only classical memory between her two stages, a classical eavesdropper with polynomially many queries guesses Bob's key except with probability $\varepsilon+\delta$, and Alice's key except with probability $2\varepsilon+\delta$.
\item For every QPKE scheme with classical keys and decryption error $\varepsilon$, an eavesdropper recovers the plaintext with probability at least $1-\varepsilon-\delta$. It makes polynomially many classical queries, followed by at most $2T$ quantum queries if the ciphertext is quantum.
\end{enumerate}
\end{theorem}

Here $T$ is the number of honest queries, and the number of queries of the eavesdropper is polynomial in $T$, in the output length of the oracle and in $1/\delta$. It does not depend on the length of Alice's memory or of the keys. Only the memory is classical: every stage may make adaptive quantum queries. Part~2 of Theorem~\ref{thm:intro-classical} cannot be improved in general. Take for instance the simple scheme that encrypts a bit $b$ as $b\oplus z$, for an independent bit $z$ that is $1$ with probability $\varepsilon$, and decrypts by returning the ciphertext. This scheme has decryption error $\varepsilon$, and no eavesdropper can recover $b$ with probability more than $1-\varepsilon$. The results also extend to protocols with more rounds, as long as Bob computes the last message and his key from the previous messages alone.

\begin{theorem}[Impossibility for quantum memory with a short description (informal)]\label{thm:intro-quantum}
In the QROM and in the QRPM, the following holds for every $\delta>0$. Suppose that Alice keeps a classical string and a quantum register between her two stages, and that the state of the register has a part of weight $\alpha$ that is a mixture of states, each within trace distance $\delta$ of a state that can be prepared with $Q'$ queries from her message, her classical string and a classical description of $L$ bits. Then a classical eavesdropper guesses Bob's key except with probability $\varepsilon/\alpha+2\delta$, and Alice's key except with probability $(1+1/\alpha)\varepsilon+2\delta$. Its number of queries is polynomial in $T$, $Q'$, $L$, $1/\alpha$, $1/\delta$ and the output length of the oracle.
\end{theorem}

This includes memory whose state has a part of weight $\alpha$ that is a mixture of product states, registers of $O(\log T)$ qubits with arbitrary entanglement, and states preparable from Alice's message and a short string by a polynomial-size quantum circuit that queries the oracle.

A random function and a random permutation with forward queries are one-way against quantum algorithms with polynomially many queries \cite{bennett1997strengths,ambainis2002quantum}. So, as in the classical work of Impagliazzo and Rudich \cite{impagliazzo1989limits}, our results rule out fully black-box constructions of QPKE with classical keys, and of the key agreement protocols above, from one-way functions. For QPKE with classical keys and key agreement with classical memory, the results in the QRPM rule them out even from one-way permutations, which is stronger, since every one-way permutation is a one-way function.

\subsection{Concurrent Work}
Concurrently and independently, Cakan, Khurana and Tomer \cite{cakan2026impossibility} proved that QPKE with classical keys is impossible in the QROM, with imperfect correctness and also with quantum ciphertexts. Their result overlaps with the QROM part of Theorem~\ref{thm:intro-classical}, and the two proofs share their main tool. Both simulate quantum queries classically with the simulator of Blanc, Docter, Strassle and Tan \cite{blanc2026quantum}, and both show with essentially the same argument from Turturean's theorem that a quantum algorithm spreads its queries over many entries. They then use Talagrand's inequality to show that the simulation fails only with exponentially small probability, while we use a coupling argument to show that it has small error under every distribution of the oracle that is close to uniform in relative entropy. The two forms are equivalent up to polynomial factors (Remark~\ref{rem:strong}). The attacks differ in how they choose the secret key. They select a key that decrypts well, with a union bound over all keys, so their number of queries grows with the length of the keys but not with the number of queries of key generation. We sample the key from its conditional distribution, which needs a bound on what the public messages reveal about the oracle, so our number of queries grows with the smaller of the length of the keys and the total number of honest queries. We also treat random permutations and quantum memory with a short classical description (Theorem~\ref{thm:intro-quantum}), which they do not consider, while their simulation also has applications to complexity classes relative to random oracles. Section~\ref{sec:overview-comparison} compares the two proofs in more detail.

\subsection{Related Work}
Austrin, Chung, Chung, Fu, Lin and Mahmoody \cite{austrin2022impossibility} began the study of QCCC key agreement in the QROM. They broke perfectly complete protocols unconditionally when one party is classical, and assuming a conjecture when both are quantum. Bouaziz-Ermann, Grilo, Vergnaud and Vu \cite{bouaziz2024towards} extended the conditional result to QPKE with classical public keys and quantum ciphertexts when decryption makes no queries. Li, Li, Li and Liu removed the conjecture in increasingly general perfectly complete settings \cite{li2024not,li2025toward,li2026cryptomania}, ending with QCCC key agreement with any number of rounds and arbitrary quantum memory between rounds \cite{li2026impossibility}. For imperfect completeness, Kitagawa, Nishimaki, Vill\'anyi and Yamakawa \cite{kitagawa2026towards} give attacks when all queries and messages before the final round are classical, and when Alice queries the oracle only classically in a constant-round protocol. Results of this kind need classical public keys, since public-key encryption with quantum public keys can be built from one-way functions \cite{barooti2023public}.

\subsection{Model}\label{sec:model}
We consider two oracle models.
\begin{itemize}
\item \emph{QROM:} a uniformly random function $F:X\to\{0,1\}^w$ on a finite set $X$, accessed through $O_F|x,y\rangle=|x,y\oplus F(x)\rangle$.
\item \emph{QRPM:} a uniformly random permutation $\pi$ of $\{0,1\}^n$, accessed only through the forward oracle $O_\pi|x,y\rangle=|x,y\oplus\pi(x)\rangle$, with no access to the inverse $\pi^{-1}$.
\end{itemize}

Alice's first stage sends a classical message $M_A$ and keeps some private memory, which is preserved between rounds and used by her second stage. Bob receives $M_A$, sends a classical reply $M_B$ and outputs a bit $K_B$. Alice's second stage receives $M_B$ and her memory and outputs a bit $K_A$. Every stage may perform arbitrary quantum computation and make adaptive quantum queries. Alice and Bob together make at most $T$ queries. In the QRPM this bound is promised only when the oracle is a permutation. We write $\varepsilon=\Pr[K_A\ne K_B]$ for the honest disagreement probability, and $\varepsilon_F$ or $\varepsilon_\pi$ when we name the oracle.

An eavesdropper $\Eve$ sees $(M_A,M_B)$, makes classical queries to the oracle (forward queries in the QRPM) and has unbounded offline computation. Probabilities are over the oracle and over all coins and measurements of the protocol and of $\Eve$.

\paragraph{Organization.}
After the technical overview in Section~\ref{sec:overview}, Section~\ref{sec:prelims} collects the preliminaries, including the hybrid argument and the bound on what the honest outputs reveal about the oracle. Section~\ref{sec:function-classical} states our results for classical memory and public-key encryption in the QROM and derives them from Theorem~\ref{lem:hint}. Section~\ref{sec:scalar} proves the classical simulation for nearly uniform oracles, and Section~\ref{sec:hint} uses it to prove Theorem~\ref{lem:hint}. Section~\ref{sec:quantum-memory} treats quantum memory, Section~\ref{sec:perm} transfers the results to random permutations, and Section~\ref{sec:open} discusses open problems.

\input{Overview}

\input{Prelims}

\input{PKE}

\input{KA}

\input{Permutations}

\section{Open Problems}\label{sec:open}

\paragraph{Arbitrary quantum memory.}
We do not know whether every two-message QCCC key agreement with imperfect completeness can be broken with polynomially many classical queries when Alice's memory is an arbitrary quantum state, such as the superposition over preimages in Section~\ref{sec:quantum-memory}. Li, Li, Li and Liu \cite{li2026impossibility} answer this for perfectly complete protocols, with any number of rounds. The question also covers protocols with more rounds in which only one party keeps classical memory. Indeed, adding an empty first message from Alice turns a two-message protocol started by Bob, whose memory may be arbitrary, into a three-message protocol in which Alice's memory is classical.

\paragraph{More rounds with classical memory.}
It is also open whether protocols with polynomially many rounds, in which both parties keep only classical memory, can be broken. Our proof needs the party that sends the last message to start from public information. This is what lets the middle hybrids give it a fresh oracle outside $\Eve$'s queries. When this party keeps memory, its memory is correlated with the oracle, and through the oracle with the other party's queries. In the classical setting, Barak and Mahmoody \cite{barak2009merkle} handle this by showing that, given the eavesdropper's view, the two parties' views are independent unless their queries meet outside the eavesdropper's queries. A quantum analog would need a substitute list for each party, kept up to date after every round, such that the two parties' histories are close to independent given the eavesdropper's view. Our substitute list only fools algorithms with few queries, while the observers and the eavesdropper make many queries after each round, so it does not give this directly.

\section*{Acknowledgments}
This project started as an attempt to rule out QCCC key agreement in the QRPM. We could only handle protocols in which Alice keeps classical memory, and Qipeng Liu pointed out that this case already rules out public-key encryption with classical keys. We thank him for this observation, for many discussions and for useful comments on this paper. We also thank Adithya Sireesh for many helpful comments. We acknowledge support from the QATCH Programme.
\medskip

The main results of this paper were obtained independently of the work of Cakan, Khurana and Tomer \cite{cakan2026impossibility}, while we were trying to strengthen our impossibility result for key agreement. After their paper appeared, we kept our original approach and added the comparison in Section~\ref{sec:overview-comparison}.

\bibliographystyle{alpha}
\bibliography{ref}
\end{document}

%% file: macros.tex
\theoremstyle{definition}
\newtheorem{theorem}{Theorem}[section]
\newtheorem{corollary}[theorem]{Corollary}
\newtheorem{lemma}[theorem]{Lemma}
\newtheorem{proposition}[theorem]{Proposition}
\newtheorem{remark}[theorem]{Remark}

\newcommand{\Eve}{\mathcal E}
\newcommand{\E}{\mathbb E}
\newcommand{\Var}{\operatorname{Var}}
\newcommand{\Inf}{\operatorname{Inf}}
\newcommand{\KL}{D_{\mathrm{KL}}}
\newcommand{\Tr}{\operatorname{Tr}}

%% file: Overview.tex
\section{Technical Overview}\label{sec:overview}

$\Eve$ sees only $M_A$ and $M_B$, and not Alice's private memory. Our attacks show that, with polynomially many classical queries, she can still guess the key almost as well as Alice does. Section~\ref{sec:overview-qpke} explains how this works when the memory is a classical string, which is all that public-key encryption needs. Section~\ref{sec:overview-qka} explains how to also handle quantum memory with a short description, and Section~\ref{sec:overview-comparison} compares our techniques with earlier and concurrent work.

\input{Overview_PKE}

\input{Overview_KA}

\subsection{Comparison with Other Techniques}\label{sec:overview-comparison}

Earlier attacks also learn heavily queried oracle points and then mimic Alice. They differ from ours in how they handle quantum queries and in where they use perfect completeness. Austrin et al.\ \cite{austrin2022impossibility} learn heavy queries classically and finish with the polynomial compatibility conjecture. They also showed that if quantum query algorithms could not be simulated classically on most oracles, some imperfectly complete protocol would resist every classical eavesdropper with polynomially many queries \cite{austrin2022impossibility,kitagawa2026towards}. The Aaronson--Ambainis theorem rules this out, and Theorem~\ref{lem:scalar} gives the simulation in a form that survives conditioning on a transcript.

Li, Li, Li and Liu \cite{li2024not,li2026cryptomania} sample a fake secret key with approximate quantum Markov chains and reprogram the oracle on a small partial assignment. The fake key decrypts correctly because the sampled view is consistent with some oracle and the scheme is perfectly complete. Their many-round attack \cite{li2026impossibility} also uses perfect completeness, through the disjointness of key supports. We instead compare probabilities of disagreement along a chain of experiments, so the honest error passes through additively.

Kitagawa, Nishimaki, Vill\'anyi and Yamakawa \cite{kitagawa2026towards} handle imperfect completeness by resampling a classical query transcript and reprogramming the oracle on it, which needs the relevant queries to be classical. Our substitute list takes the place of the transcript when Alice's queries are quantum, and the middle hybrids of our chain play the role of their reprogramming lemma.

Cakan, Khurana and Tomer \cite{cakan2026impossibility} prove the same impossibility for public-key encryption in the QROM, and the two proofs are closely related. Both use the simulator of Blanc, Docter, Strassle and Tan \cite{blanc2026quantum}, which queries the entries with large expected query weight. Both also show that the query weight is spread out with essentially the same argument. Their stable query pattern lemma is our bound~\eqref{eq:spread}, proved with random labels in place of our random signs. The proofs differ in the concentration step. They use Talagrand's convex distance inequality to show that the simulation fails only with exponentially small probability. We use a coupling argument to show that it has small error under every distribution of bounded relative entropy (Theorem~\ref{lem:scalar}). The two forms are equivalent up to polynomial factors (Remark~\ref{rem:strong}).

The attacks follow the same template. They learn some answers of the oracle, decrypt with a made-up key on the oracle reprogrammed by a made-up transcript, and pay for conflicts with the hybrid argument. They differ in how they choose the key. Their attacker selects a key and a transcript under which decryption rarely fails, with a union bound over all keys, and decrypts in a random one of polynomially many rounds. It needs nothing about key generation, and its number of queries grows with the length of the keys. Our attacker samples the key from its conditional distribution after querying the likely entries of a substitute list. This needs the information bound of Lemma~\ref{lem:info}, and our number of queries grows with the smaller of the length of the keys and the total number of honest queries. Their attacker ends with one run of decryption, which makes quantum queries, while ours applies Theorem~\ref{lem:scalar} once more to be classical when the ciphertext is classical.

%% file: Overview_PKE.tex
\subsection{Classical Memory and Public-Key Encryption}
\label{sec:overview-qpke}

We write $M_A$ for Alice's message and $M_B$ for Bob's reply, and view the oracle as a table $H$ of bits indexed by a set $\mathcal D$ of entries. A query to an oracle with $w$-bit outputs can be made with $w$ queries to $H$, and we take $w=1$ in this overview. For a list $S$ of entries with their corresponding values (their images under the oracle), $U_S$ is the distribution of tables that agree with $S$ and are uniform elsewhere, and $X[S]$ is the table that agrees with $S$ on its entries and with $X$ elsewhere. We write $P_{H\mid Y}$ for the distribution of $H$ given the value of $Y$, $I(X;Y)$ for mutual information and $\KL(P\|Q)$ for relative entropy. The main results of this subsection follow from our key tool, the following theorem.

\begin{theorem}[Guessing Without Private Information (informal Theorem~\ref{lem:hint})]\label{overview:hint}
Let Alice's \emph{private information} $R$ be any classical string that she could compute before Bob runs (for example, her classical memory between the two rounds). It may depend on the oracle $H$, on $M_A$ and on Alice's randomness. Let $\mathsf{Guess}$ be a quantum algorithm that makes at most $Q$ queries and, on input $(M_A,R,M_B)$, outputs Bob's bit $K_B$ except with probability $\varepsilon$. Then for every $0<\delta<1$ there is a classical $\Eve$ that, given only $(M_A,M_B)$, guesses $K_B$ correctly except with probability $\varepsilon+\delta$, using $\operatorname{poly}\big(T,Q,1/\delta,I(H;M_A,R)\big)$ classical queries.
\end{theorem}

In key agreement, $R$ is Alice's memory and $\mathsf{Guess}$ is her second stage, so $\varepsilon$ is the honest disagreement probability, and $\Eve$ guesses Alice's bit correctly except with probability $2\varepsilon+\delta$. For public-key encryption, $M_A$ is the public key, $R$ the decryption key, $M_B$ the ciphertext, $K_B$ the plaintext and $\mathsf{Guess}$ the decryption algorithm. Section~\ref{sec:overview-qka} generalizes this to quantum memory, by taking for $R$ a short description of a state that can replace Alice's memory.

\paragraph{The starting point: sample and reprogram.}
If $\Eve$ knew $R$, she would simply run $\mathsf{Guess}$. The natural attack samples $R$ from its distribution given her view, that is, given $M_A$ and the answers to her queries so far. The difficulty is that $R$ is correlated with the oracle, which $\mathsf{Guess}$ queries again. When Alice's first stage queries classically, its \emph{query list} $L$, i.e., the entries it queried with their values, captures all of this correlation, since the other entries stay uniform given $L$. Attacks on classical key agreement \cite{barak2009merkle} use this as follows.
\begin{enumerate}
\item $\Eve$ queries every entry that is likely to be in $L$ given $\Eve$'s view.
\item She samples a fake query list $L'$ and fake private information $R'$ consistent with $\Eve$'s view.
\item She runs $\mathsf{Guess}$ with $R'$, answering queries to entries of $L'$ with their values in $L'$ and all other queries with the real oracle.
\item Since she queried every likely entry, Bob and $\mathsf{Guess}$ rarely query an entry where $L$ and $L'$ differ, so the substitution barely changes the probability that $\mathsf{Guess}$ disagrees with Bob.
\end{enumerate}
When Alice's first stage queries in superposition, \emph{there is no query list}. Then $R$ can be correlated with many entries at once, and no small set of entries leaves the rest uniform.

\paragraph{Our idea: substitute list.}
We replace the true query list $L$ by a \emph{substitute list} $S$ of polynomially many entries with their values. $S$ needs to satisfy the property that the entries outside $S$ look uniform to the algorithm that decides whether the attack succeeds, which we call the \emph{disagreement algorithm} $A_{\ne}$. Given $(M_A,R)$ and quantum access to the oracle, $A_{\ne}$ runs Bob on $M_A$ to get $M_B$ and $K_B$, then runs $\mathsf{Guess}$ on $(M_A,R,M_B)$, and outputs $1$ if the output of $\mathsf{Guess}$ differs from $K_B$. Given the oracle and $M_A$, Bob's run is independent of $R$. So on an oracle drawn from $P_{H\mid M_A,R}$, the algorithm $A_{\ne}$ reproduces the honest experiment and outputs $1$ with probability $\varepsilon$. The attack of $\Eve$, described in more detail below, samples a pair $(R',S')$ and runs $\mathsf{Guess}$ on $(M_A,R',M_B)$ with the oracle reprogrammed on $S'$. So the entries outside $S$ must also look uniform to the variant of $A_{\ne}$ that runs $\mathsf{Guess}$ in this way, with $(R',S')$ instead of $R$. We call $S$ an \emph{$\eta$-substitute list} if every quantum algorithm $A$ that is given $(M_A,R,S)$, makes at most $t=T+2Q+1$ queries and outputs one bit satisfies
\begin{equation}\label{eq:overview-substitute}
 \Big|\Pr_{H\sim P_{H\mid M_A,R,S}}\big[A^{H}(M_A,R,S)=1\big]
 -\Pr_{H\sim U_S}\big[A^{H}(M_A,R,S)=1\big]\Big|\;\le\;\eta
\end{equation}
on average over $(M_A,R,S)$. The query list $L$ is a $0$-substitute list. If the entries outside $S$ look uniform to $A_{\ne}$, we can replace them by fresh bits without changing $\Eve$'s error much. Then nothing outside $S$ ties the oracle to $R$, and the true pair $(R,S)$ and a resampled pair $(R',S')$ become interchangeable, as in the classical attack.

However, the substitute list depends on $R$, so $\Eve$ cannot build it. In the analysis, an \emph{observer} $\mathsf{Obs}$ who knows $M_A$ and $R$ builds it with classical queries, using two ingredients.

The first ingredient bounds what $R$ can reveal. Conditioned on any classical outcome of the honest parties, the oracle is within relative entropy $O(T)$ of uniform. This follows from the polynomial method \cite{beals2001quantum}, which writes the probability of the outcome as a sum of squared amplitudes, each a polynomial of degree at most $T$, together with the Bonami lemma \cite{odonnell2014analysis}. So $I(H;M_A,R)\le O(T)$, however long $R$ is. The observer builds $S$ greedily from the empty list. As long as there exists some classical algorithm $C$ that is given $(M_A,R,S)$, makes at most $k$ queries and violates \eqref{eq:overview-substitute}, she runs it on the real oracle and adds its queries and their answers to $S$. Finding such a $C$ is offline computation, since both distributions in \eqref{eq:overview-substitute} are determined by $(M_A,R,S)$. By the chain rule and Pinsker's inequality, each run lowers $\KL(P_{H\mid M_A,R,S}\|U_S)$ by $\Omega(\eta^2)$ on average. Since it starts at $I(H;M_A,R)\le O(T)$ on average, the observer makes $O(T/\eta^2)$ runs in expectation, and $S$ has expected length $O(kT/\eta^2)$.

The second ingredient shows that the substitute list also fools quantum algorithms. When the observer stops, \eqref{eq:overview-substitute} holds for classical algorithms, but we need it for quantum algorithms. The observer can only use classical algorithms, because their queries are entries that can be added to $S$. Here we use the conjecture of Aaronson and Ambainis, recently proved by Turturean \cite{aaronson2014need,turturean2026proof}.

\begin{theorem}[Aaronson--Ambainis]\label{overview:aa}
Every polynomial $g:\{0,1\}^n\to[0,1]$ of degree at most $d\ge1$ has a variable $i$ with $\Inf_i(g)\ge\Omega\big(\Var(g)^{5/2}/d^6\big)$.
\end{theorem}

It gives the following simulation, which is the technical heart of the attack.

\begin{theorem}[Classical Simulation for Nearly Uniform Oracles (informal Theorem~\ref{lem:scalar})]\label{overview:scalar}
Let $A$ be a quantum algorithm with $t$ quantum queries and one output bit, and let $B,z>0$. Then there exists one classical algorithm $C$ with $\operatorname{poly}(t,1+B,1/z)$ classical queries whose probability of outputting $1$ is within $z$ of that of $A$, under every distribution $P$ of the oracle with $\KL(P\|U)\le B$.
\end{theorem}

The classical algorithm $C$ is based on the simulator of Blanc, Docter, Strassle and Tan \cite{blanc2026quantum}. Let $p_{j,i}(h)$ be the weight that the $j$-th query of $A$ puts on entry $i$ when the oracle is $h$. For a list $D$ of entries with their answers, $a_i(D)=\E_{h\sim U_D}\big[\sum_jp_{j,i}(h)\big]$ measures how much $A$ is expected to query entry $i$ when the entries in $D$ are known and all other entries are uniform. Starting from the empty list, $C$ queries any entry $i$ with $a_i(D)>\xi$ and adds it to $D$. Then it fills all entries outside $D$ with random bits and outputs the result of running $A$ on this table, which needs no further queries. The weights $a_i(D)$ sum to at most $t$, so $C$ makes roughly $t/\xi$ classical queries.

Two facts show that the output of $C$ is close to that of $A$. First, each query of $A$ is spread over many entries outside $D$:
\[
 \E_{h\sim U_D}\Big[\sum_{i\notin D}p_{j,i}(h)^2\Big]\;\le\;\kappa
 \;=\;\operatorname{poly}(t)\,\xi^{2/5}.
\]
Indeed, for any signs $\sigma_i\in\{\pm1\}$, the polynomial $\sum_{i\notin D}\sigma_ip_{j,i}$ has degree at most $2t$, and each of its influences is $O(t\xi)$ by the hybrid argument \cite{bennett1997strengths}, since $a_i(D)\le\xi$ for $i\notin D$. As a polynomial with large variance has an influential variable (Theorem~\ref{overview:aa}), its variance is at most $\operatorname{poly}(t)\,\xi^{2/5}$. Averaging over the signs bounds $\sum_{i\notin D}\Var(p_{j,i})$ in the same way, and the squared means add at most $\xi$.

Second, if $\KL(P\|U)\le B$, then $P$ differs from uniform on few entries. We draw $h\sim U_D$ and $h^*\sim P$ conditioned on $D$ together, entry by entry, so that they differ at entry $i$ with the smallest possible probability $d_i$. By Pinsker's inequality, $d_i^2$ is at most the relative entropy of entry $i$, and by the chain rule these add up to at most $B$ on average over $D$.

Finally, by the Cauchy--Schwarz inequality, the two facts imply that each query of $A$ puts expected weight at most $\sqrt{\kappa B}$ on the entries where $h$ and $h^*$ differ. By the hybrid argument, $A$ then outputs $1$ with almost the same probability on $h$ and on $h^*$, and a small $\xi$ makes the difference at most $z$. In short, since no entry outside $D$ receives much of the weight of the queries of $A$, the few entries where $P$ differs from uniform barely affect its output.

Equipped with this strong classical simulation tool (Theorem~\ref{overview:scalar}), we can now show that the substitute list $S$ that the observer builds greedily in the first ingredient also fools quantum algorithms. Let $k$ be the number of classical queries of the simulators that the theorem gives for algorithms with $t$ queries, with $z=\eta$ and $B=O(T/\eta)$. Once no classical algorithm with $k$ queries violates \eqref{eq:overview-substitute}, take any quantum algorithm $A$ with $t$ queries and let $C$ be its simulator. Outside $S$, the distribution $U_S$ is uniform, and $P_{H\mid M_A,R,S}$ is within relative entropy $B$ of uniform except with probability $O(\eta)$, by the first ingredient. So $C$ is within $\eta$ of $A$ under both distributions, and since $C$ does not violate \eqref{eq:overview-substitute}, the two output probabilities of $A$ differ by at most $3\eta$. Hence $S$ is an $O(\eta)$-substitute list.

\paragraph{The attack.}
With a substitute list in place of the query list, the four steps of the classical attack become the following.
\begin{enumerate}
\item The attacker classically queries every entry that would lie in $S$ with probability more than $\beta$, given her view $V$ so far.
\item She samples a fake pair $(R',S')$ from the joint distribution of $(R,S)$ given $V$.
\item She runs $\mathsf{Guess}$ on $(M_A,R',M_B)$ with the oracle reprogrammed on $S'$. Queries to entries of $S'$ get the values listed in $S'$, and all other queries go to the real oracle.
\item Since she queried every entry that is likely to lie in $S$, Bob and $\mathsf{Guess}$ rarely query an entry where $S$ and $S'$ differ, and the entries outside them look uniform, so using $(R',S')$ in place of $(R,S)$ barely changes the probability that $\mathsf{Guess}$ disagrees with Bob.
\end{enumerate}

We denote by $\Eve_{\mathrm q}$ the attack described in the steps above. It is a quantum attack, since step~3 runs $\mathsf{Guess}$, which makes quantum queries. Steps~1 and~2 make only classical queries and do not use $M_B$, and step~3 answers each query of $\mathsf{Guess}$ to the reprogrammed oracle with two quantum queries to the real oracle. We first analyze $\Eve_{\mathrm q}$, and then obtain the final, classical attack $\Eve$ by replacing step~3 with a classical simulation.

Recall that the observer $\mathsf{Obs}$ knows $M_A$ and $R$ and builds $S$ with classical queries. $\Eve_{\mathrm q}$ does not know $S$, but she can compute its distribution given her view $V$, which is all that steps~1 and~2 need. In the analysis, $\mathsf{Obs}$ and $\Eve_{\mathrm q}$ build the substitute list $S$ together, and $S$ also records the queries of $\Eve_{\mathrm q}$, so that $S$ contains her view $V$. We start from the empty list. $\mathsf{Obs}$ adds queries until $S$ is a substitute list. Then $\Eve_{\mathrm q}$ queries an entry that is likely to lie in $S$, and $\mathsf{Obs}$ again adds queries until $S$ is a substitute list. This repeats until no entry outside $V$ is likely to lie in $S$. Each query of $\Eve_{\mathrm q}$ is an entry that $\mathsf{Obs}$ has already queried with probability more than $\beta$, so in expectation $\Eve_{\mathrm q}$ makes at most $1/\beta$ times as many queries as $\mathsf{Obs}$.

To study the success of the proposed attack, we compare $\Eve_{\mathrm q}$ with the honest run, whose disagreement probability is $\varepsilon$, along a chain of hybrids. Given $V$, the pairs $(R,S)$ and $(R',S')$ are independent and identically distributed. In each hybrid, a table $X$ is drawn, Bob and $\mathsf{Guess}$ query it, possibly reprogrammed on $S'$, and $\mathsf{Guess}$ receives $(M_A,R',M_B)$.
\begin{itemize}
\item Hybrid~0 is the run of $\Eve_{\mathrm q}$: $X$ has distribution $P_{H\mid M_A,R,S}$, Bob queries $X$ and $\mathsf{Guess}$ queries $X[S']$.
\item Hybrids~1 and~2 draw $X$ from $U_S$ and from $U_V$, and hybrid~3 also gives Bob the oracle $X[S']$.
\item Hybrid~4 is an honest run with $(R',S')$ in place of $(R,S)$: $X$ has distribution $P_{H\mid M_A,R',S'}$, and both query $X$.
\end{itemize}
The steps $0\to1$ and $3\to4$ replace the entries outside a substitute list, so each costs $O(\eta)$ by \eqref{eq:overview-substitute}. The steps $1\to2$ and $2\to3$ change the oracle only on entries of $S$ or $S'$ that $\Eve_{\mathrm q}$ did not query, and by step~1 each such entry lies there with probability at most $\beta$. By the hybrid argument \cite{bennett1997strengths}, changing the oracle on such a random set changes the output probabilities of a $t$-query algorithm by $O(t\sqrt\beta)$. Altogether,
\[
 \Pr[\Eve_{\mathrm q}\ne K_B]\;\le\;\varepsilon
 +\underbrace{O(\eta)}_{\text{hybrids }0\to1,\ 3\to4}
 +\underbrace{O(t\sqrt\beta)}_{\text{hybrids }1\to2,\ 2\to3} .
\]

If $M_B$ is quantum, $\Eve_{\mathrm q}$ is already the attack, since the hybrids do not use that $M_B$ is classical. Otherwise, $\Eve$ replaces step~3 by the simulation of Theorem~\ref{overview:scalar}. Given $(M_A,M_B)$, $K_B$ and $V$, the oracle is typically within relative entropy $O(T)$ of uniform, by the first ingredient, so the simulation works whether $K_B=0$ or $K_B=1$. Suitable polynomial choices of $\eta$, $\beta$ and $z$ then give $\Pr[\Eve\ne K_B]\le\varepsilon+\delta$.

\paragraph{Random permutations.}
For a forward-only random permutation, our argument does not apply directly, since the entries of the oracle are not independent. Instead, we use that such a permutation is hard to distinguish from a random function: by Zhandry's bound \cite{zhandry2015note}, replacing a random function on $\{0,1\}^n$ by a random permutation changes the probability of any event of an experiment with $t$ queries by $O((t+1)^3/2^n)$. We apply this to the whole experiment, consisting of the honest run and the classical $\Eve$ that our argument gives for a random function. Both the honest error and the error of $\Eve$ then change by at most $\operatorname{poly}(T,1/\delta)/2^n$. When $2^n$ is so small that this is not useful, $\Eve$ instead queries the entire permutation, which then takes only polynomially many queries, samples Alice's memory given the permutation and $M_A$, and runs Alice's second stage offline (Section~\ref{sec:perm}).

%% file: Overview_KA.tex
\subsection{Key Agreement with Quantum Memory}\label{sec:overview-qka}

We now extend the attack to the quantum memory setting. The starting point is the crucial observation that Theorem~\ref{overview:hint} does not need $R$ to be Alice's memory. Any classical string that depends only on the oracle, on $M_A$ and on Alice's coins can be used, as long as it reveals little about the oracle and lets an algorithm $\mathsf{Guess}$ with few queries guess Bob's bit. So when Alice's memory is quantum, it suffices to find a short classical description of a state that serves her second stage about as well as her memory does and that can be prepared with few queries. Then $\mathsf{Guess}$ prepares this state and runs her second stage on it. The description may depend on the whole oracle table.

\begin{theorem}[Quantum Memory with a Short Description (informal Theorem~\ref{thm:description})]\label{overview:main}
Suppose that, given the oracle and $M_A$, Alice's memory is a mixture $\rho=\alpha\rho_1+(1-\alpha)\rho_0$, where $\rho_1$ is a mixture of states that are each close to a state that can be prepared with $Q'$ queries from $M_A$ and some $L$-bit string, and $\rho_0$ is an arbitrary state. Then for every $\delta>0$, a classical $\Eve$ with a number of queries polynomial in $T$, $Q'$, $L$ and $1/\delta$ guesses Bob's key except with probability $\varepsilon/\alpha+\delta$, and Alice's key except with probability $(1+1/\alpha)\varepsilon+\delta$.
\end{theorem}

This covers three natural cases: $\rho_1$ is a mixture of product states, the memory is a register of $O(\log T)$ qubits that may be arbitrarily entangled with the rest of the system, or the memory can be prepared again from $M_A$ and a short string by a quantum circuit with polynomially many gates and queries, even if it is highly entangled.

The main argument goes as follows. Fix the oracle $H=h$ and Alice's message $M_A=m$. On each possible reply $M_B=\ell$, Alice's second stage processes her memory and outputs a bit, so there are positive operators $E^0_\ell$ and $E^1_\ell$, the POVM elements of the measurement it performs, such that from a state $\omega$ it outputs the bit $a$ with probability $\Tr(E^a_\ell\,\omega)$, where $\Tr$ denotes the trace. Given $h$ and $m$, Bob's reply $M_B$ and output $K_B$ do not depend on Alice's memory. So if her second stage starts from a state $\omega$, it disagrees with Bob with probability
\[
 d_{h,m}(\omega)\;=\;\sum_{\ell,k}\Pr[M_B=\ell,\,K_B=k\mid h,m]\,
 \Tr\big(E^{1-k}_{\ell}\,\omega\big)\;=\;\Tr(E_{h,m}\,\omega),
\]
which sums, over every reply $\ell$ and bit $k$ of Bob, the probability that Alice outputs the other bit $1-k$. Here $E_{h,m}=\sum_{\ell,k}\Pr[M_B=\ell,K_B=k\mid h,m]\,E^{1-k}_\ell$. The disagreement probability $d_{h,m}(\omega)$ is linear in $\omega$. Since $d_{h,m}\ge0$ and $\rho=\alpha\rho_1+(1-\alpha)\rho_0$, linearity gives $d_{h,m}(\rho_1)\le d_{h,m}(\rho)/\alpha$. As $\rho_1$ is a mixture of states, at least one of them, say $\phi$, satisfies $d_{h,m}(\phi)\le d_{h,m}(\rho)/\alpha$. Let $\phi'$ be a state with a short description that is close to $\phi$. Since $d_{h,m}$ changes by at most the trace distance, $\phi'$ has almost the same disagreement probability as $\phi$. Moreover, $d_{h,m}$ already averages over Bob's replies, so $\phi'$ does not depend on $M_B$. The $L$-bit description $J$ of $\phi'$ depends on the whole table, but it takes at most $2^L$ values, so $I(H;M_A,J)\le O(T)+L$. Theorem~\ref{overview:hint} with $R=J$ then gives the theorem, where $\mathsf{Guess}$ prepares the state from $J$ and runs Alice's second stage on it.

So for quantum memory we ask that it can be prepared again with polynomially many queries, rather than look for a substitute list of what it depends on. A substitute list cannot replace quantum memory in general. For example, the phase state $\sum_{x\in\mathcal D}(-1)^{H(x)}|x\rangle$ is correlated with every entry of the oracle, so no polynomial number of classical queries makes the rest of the oracle look independent of it. Yet one quantum query prepares it, so the theorem covers it.

What remains is memory that is easy for Alice to obtain together with her message, but hard to prepare again from the message alone. For example, Alice may query the oracle on a uniform superposition, measure the answer $y$, send it, and keep the uniform superposition over the preimages of $y$. This costs her one query, while preparing the state from $y$ alone would find a preimage of $y$, which takes many queries when $y$ is long. Whether such memory can be handled remains open (Section~\ref{sec:open}).

%% file: Prelims.tex
\section{Preliminaries}\label{sec:prelims}

\paragraph{Notation.}
We write $\log$ for the natural logarithm, $I(X;Y)$ for mutual information, and $P_{H\mid Z=z}$, or $P_{H\mid Z}$, for the distribution of $H$ given $Z=z$. For distributions $P$ and $Q$ on a finite set, $\KL(P\|Q)$ is the relative entropy and $d_{\mathrm{TV}}(P,Q)$ the total variation distance. The trace distance between quantum states $\rho$ and $\sigma$ is $\frac12\|\rho-\sigma\|_1$. We use the chain rule for relative entropy, the data processing inequality, Pinsker's inequality $\KL(P\|Q)\ge2\,d_{\mathrm{TV}}(P,Q)^2$, and Ville's inequality: a nonnegative supermartingale with mean $\mu$ at time $0$ ever reaches a value of at least $B>0$ with probability at most $\mu/B$.

\paragraph{Oracles as tables of bits.}
We view an oracle as a table $H$ of bits indexed by a finite set $\mathcal D$ of entries, queried through $O_H|i,b\rangle=|i,b\oplus H_i\rangle$. A uniformly random function $F:X\to\{0,1\}^w$ is the table of its $w|X|$ output bits, which are independent and uniform. A query to $F$ can be made with $w$ bit queries, one for each output bit, and a classical query to $F(x)$ answers every bit query at $x$. So a protocol with $T$ queries to $F$ makes at most $wT$ bit queries. We work with bit tables throughout, so in lemmas below $T$ counts bit queries and we apply them with $wT$ in place of $T$.

A \emph{list} $S$ is a set of entries together with values for them. We write $U_S$ for the uniform distribution on tables that agree with $S$, and, for a table $X$, we write $X[S]$ for the table that agrees with $S$ on the entries of $S$ and with $X$ elsewhere. We identify $S$ with its set of entries when convenient. A query to $X[S]$ can be made with two queries to $X$: compute $X_i$ into a fresh qubit, add the value of $X[S]$ at $i$ to the answer qubit, taking it from $S$ or from the fresh qubit, and uncompute $X_i$. The same works for a function $F$ whose values are changed on a list of bits.

When an algorithm is \emph{given} some classical inputs, it starts from a state determined by them, uses fresh randomness, and learns about the oracle only through its own queries. For a distribution $P$ on tables and an algorithm $A$ with one output bit, $\Pr_P[A=1]$ is the probability that $A$ outputs $1$ when its oracle is drawn from $P$.

A \emph{decision tree} of depth $k$ makes at most $k$ classical queries to a table, each chosen from the answers so far, and then outputs a value computed from the answers. A \emph{randomized} decision tree is a probability distribution over decision trees.

\paragraph{Query magnitudes and the hybrid argument.}
Let $A$ be a quantum algorithm that makes at most $t$ queries. We purify it, defer its measurements to the end, and pad it to make exactly $t$ queries. Let $\psi_j(h)$ be its state just before its $j$-th query when the oracle is $h$. The \emph{query magnitude} of entry $i$ at query $j$ is $p_{j,i}(h)=\|\Pi_{i}\psi_j(h)\|^2$, where $\Pi_i$ projects onto address $i$ and answer qubit $|-\rangle=(|0\rangle-|1\rangle)/\sqrt2$. So $\sum_ip_{j,i}(h)\le1$. Flipping $h_i$ changes $O_h$ only on the range of $\Pi_i$, where it changes the sign.

\begin{lemma}[Hybrid argument \cite{bennett1997strengths}]\label{lem:hybrid}
Let $h$ and $h'$ be tables that differ only on a set $Y$ of entries, and let $p_j(Y)=\sum_{i\in Y}p_{j,i}(h)$. Then the final states of $A$ on $h$ and on $h'$ are at distance at most $2\sum_j\sqrt{p_j(Y)}$, and the probabilities that $A$ outputs $1$ differ by at most $4\sum_j\sqrt{p_j(Y)}$.
\end{lemma}

\begin{proof}
Replace the oracle $h$ by $h'$ one query at a time, starting from the last query. The $j$-th replacement changes the final state by $\|(O_h-O_{h'})\psi_j(h)\|\le2\sqrt{p_j(Y)}$, because the unitaries after the $j$-th query preserve distances. The triangle inequality gives the first bound. For unit vectors $\psi,\psi'$ and a projection $\Pi$, $\big|\|\Pi\psi\|^2-\|\Pi\psi'\|^2\big|\le2\|\psi-\psi'\|$, which gives the second bound.
\end{proof}

\begin{corollary}[Changing the oracle on a rarely queried set]\label{cor:rare}
Let $h$ be a random table and $Y$ a random set of entries, such that $Y$ is independent of the pair formed by $h$ and the input of $A$, and $\Pr[i\in Y]\le\beta$ for every entry $i$. Let $h'$ be any table that agrees with $h$ outside $Y$. Then the probabilities that $A$ outputs $1$ on $h$ and on $h'$ differ by at most $4t\sqrt\beta$ in expectation.
\end{corollary}

\begin{proof}
By independence, $\E[p_j(Y)]=\sum_i\E[p_{j,i}(h)]\Pr[i\in Y]\le\beta$. By Lemma~\ref{lem:hybrid} and Jensen's inequality, the expected difference is at most $4\sum_j\sqrt{\E[p_j(Y)]}\le4t\sqrt\beta$.
\end{proof}

This bound is of the same type as the one-way to hiding lemma \cite{ambainis2019quantum}: since $Y$ is independent of the algorithm, measuring one of its queries finds an entry of $Y$ with probability at most $\beta$ on average.

\paragraph{Classical outcomes reveal little about the oracle.}
The next lemma is what makes the number of queries of our attacks independent of the length of the honest parties' outputs.

\begin{lemma}[Information bound]\label{lem:info}
Let $H$ be a table of independent uniform bits. Run quantum algorithms on $H$ one after another, each starting from the classical outputs of the earlier ones and from a fresh state that is independent of $H$, and let them make at most $T$ queries in total on every run. Let $Z$ be any function of their classical outputs. Then for every $z$ with $\Pr[Z=z]>0$,
\[
 \KL\big(P_{H\mid Z=z}\,\big\|\,U\big)\le T\log9 .
\]
Consequently $I(H;Z)\le T\log9$, and $I(H;Z,J)\le T\log9+\log m$ for every random variable $J$ with at most $m$ values.
\end{lemma}

\begin{proof}
Purify all algorithms and defer all measurements to the end, so that the event $Z=z$ corresponds to a projection applied to a final state $a(h)$. If the number of queries of an algorithm depends on earlier outcomes, pad it with oracle calls whose answer qubit is $|+\rangle$, which act as the identity, so that the purified process makes its oracle calls in a fixed order. Write the table in signs $(-1)^{h_i}$. Each oracle unitary is affine in these signs, and all other operations do not depend on $h$, so every coordinate of $a(h)$ is a polynomial of degree at most $T$ in the signs \cite{beals2001quantum}. The probability of $z$ on table $h$ is $w(h)=\sum_k|a_k(h)|^2$, the squared norm of the projected coordinates, and $P_{H\mid Z=z}$ has density $w/\E_U[w]$ with respect to $U$.

The Bonami lemma \cite{odonnell2014analysis} states that $\E_U[g^4]\le9^T\E_U[g^2]^2$ for every real polynomial $g$ of degree at most $T$. Apply it to the real and imaginary parts $g$ of each coordinate, and use the triangle inequality for the norm $\|\cdot\|_2=\E_U[(\cdot)^2]^{1/2}$:
\[
 \|w\|_2\le\sum_g\|g^2\|_2=\sum_g\E_U[g^4]^{1/2}
 \le3^T\sum_g\E_U[g^2]=3^T\E_U[w].
\]
By Jensen's inequality,
\[
 \KL\big(P_{H\mid Z=z}\,\big\|\,U\big)
 =\E_{P_{H\mid Z=z}}\Big[\log\frac{w}{\E_U[w]}\Big]
 \le\log\frac{\E_U[w^2]}{\E_U[w]^2}\le T\log9 .
\]
Averaging over $z$ gives $I(H;Z)\le T\log9$, and $I(H;Z,J)=I(H;Z)+I(H;J\mid Z)\le T\log9+\log m$.
\end{proof}

\paragraph{The Aaronson--Ambainis theorem.}
For $g:\{0,1\}^I\to\mathbb R$ and $i\in I$, the influence of $i$ is $\Inf_i(g)=\E_x\big[(g(x)-g(x^{\oplus i}))^2\big]$, where $x$ is uniform and $x^{\oplus i}$ is $x$ with its $i$-th bit flipped.

\begin{theorem}[\cite{aaronson2014need,turturean2026proof}]\label{thm:AA}
There is an absolute constant $c_0>0$ such that every polynomial $g:\{0,1\}^I\to[0,1]$ of degree at most $d\ge1$ with $\Var(g)>0$ has a variable $i$ with
\[
 \Inf_i(g)\ge c_0\,\frac{\Var(g)^{5/2}}{d^6}.
\]
\end{theorem}

%% file: PKE.tex
\section{Classical Memory and Public-Key Encryption}\label{sec:function-classical}

This section states our results for classical memory in the QROM and derives them from one theorem, which Sections~\ref{sec:scalar} and~\ref{sec:hint} prove. Section~\ref{sec:perm} transfers the results to the QRPM. We write $T_1$, $T_2$ and $T_3$ for bounds on the numbers of queries of Alice's first stage, of Bob and of Alice's second stage, with $T_1+T_2+T_3=T$.

\begin{theorem}[Key agreement with classical memory]\label{thm:function-classical}
Let $F:X\to\{0,1\}^w$ be a uniformly random function, and suppose that the memory Alice keeps between rounds is a classical string $R$. Let $\ell$ be such that $(M_A,R,M_B)$ takes at most $2^\ell$ values. For every $0<\delta<1$ there is a classical $\Eve$ that is given $(M_A,M_B)$, makes a number of queries polynomial in $w(T_2+T_3)$, $\min(wT,\ell)$ and $1/\delta$, and outputs a bit $\widehat K$ with
\[
 \Pr[\widehat K\ne K_B]\le\varepsilon_F+\delta,\qquad
 \Pr[\widehat K\ne K_A]\le2\varepsilon_F+\delta .
\]
\end{theorem}

Explicitly, $\Eve$ makes $O\big((w(T_2+T_3)+1)^{20}(\min(wT,\ell)+1)^{9/2}\delta^{-20}\big)$ queries. This does not depend on $|X|$. Alice's first stage enters only through $\min(wT,\ell)$, so the number of queries is polynomial both when the messages and $R$ are short, however many queries the first stage makes, and when all stages make few queries, however long $R$ is. Only the memory is classical. Alice's first stage may make quantum queries to produce $M_A$ and $R$, and her second stage may query adaptively after seeing $M_B$.

In the next theorem, $R$ can be any classical string that is computed before Bob runs, and $\mathsf{Guess}$ any algorithm that uses it to guess Bob's bit.

\begin{theorem}[Guessing without private information]\label{lem:hint}
Let $H$ be a table of independent uniform bits. Let $M_A$ be a classical string produced by a quantum algorithm with access to $H$, and let $R$ be a classical string that may depend on $H$, on $M_A$ and on the randomness of this algorithm. Let Bob be a quantum algorithm that is given $M_A$, uses fresh randomness, makes at most $T_2$ queries on every table, and outputs a reply $M_B$ and a bit $K_B$. Let $\mathsf{Guess}$ be a quantum algorithm that is given $(M_A,R,M_B)$, makes at most $Q$ queries on every input and table, and outputs $K_B$ except with probability $\varepsilon$. Let $A=1+I(H;M_A,R)$ and $0<\delta<1$.
\begin{enumerate}
\item If $M_B$ is classical, let $A'=1+I(H;M_A,M_B,K_B)$. There is a classical $\Eve$ that is given $(M_A,M_B)$, makes a number of queries polynomial in $T_2+Q$, $A$, $A'$ and $1/\delta$, and outputs $K_B$ except with probability at most $\varepsilon+\delta$.
\item If $M_B$ is a quantum register, there is an $\Eve$ that is given $M_A$ and $M_B$, makes a number of classical queries polynomial in $T_2+Q$, $A$ and $1/\delta$, and then runs $\mathsf{Guess}$ once, on $M_B$ and classical inputs of her choice, with an oracle that agrees with $H$ outside a list she knows. She outputs $K_B$ except with probability at most $\varepsilon+\delta$.
\end{enumerate}
\end{theorem}

The queries of the algorithm that produces $M_A$ enter only through $A$ and $A'$. Section~\ref{sec:queries} gives the polynomials explicitly.

\begin{proof}[Proof of Theorem~\ref{thm:function-classical}]
View $F$ as a table of $w|X|$ bits. Alice's first stage produces $M_A$ and $R$, and Bob makes at most $wT_2$ bit queries. Let $\mathsf{Guess}$ be Alice's second stage, stopped after $T_3$ queries, which does not change honest runs. It makes at most $Q=wT_3$ bit queries and outputs $K_A$, so it outputs $K_B$ except with probability $\varepsilon_F$. Lemma~\ref{lem:info}, applied to Alice's first stage followed by Bob, gives $A,A'\le1+wT\log9$. Since $(M_A,R)$ and $(M_A,M_B,K_B)$ take at most $2^{\ell+1}$ values, also $A,A'\le1+(\ell+1)\log2$. Part~1 of Theorem~\ref{lem:hint}, with $wT_2$ in place of $T_2$, gives an $\Eve$ with the stated number of bit queries, by Section~\ref{sec:queries}, and one classical query to $F(x)$ answers all bit queries at $x$. This proves the bound for $K_B$, and adding $\Pr[K_A\ne K_B]=\varepsilon_F$ gives the bound for $K_A$.
\end{proof}

\paragraph{More rounds.}
Theorem~\ref{lem:hint} uses only that Bob's run starts from public information, not that the protocol has two messages. So Theorem~\ref{thm:function-classical} also holds for protocols with any number of rounds, as long as Bob computes the last message and $K_B$ without private memory, and Alice's memory at that point is classical. Take $M_A$ to be the transcript before the last message. The run of both parties up to that point is one quantum algorithm that produces $M_A$ and Alice's memory, so Lemma~\ref{lem:info} still bounds the information they reveal, and the memories kept in earlier rounds may even be quantum. This covers encryption under a public key that the parties generate interactively. It does not cover protocols in which the last message depends on private memory, even when both parties keep only classical memory (Section~\ref{sec:open}).

\begin{corollary}[Public-key encryption]\label{cor:qpke}
Let $(\mathrm{Gen},\mathrm{Enc},\mathrm{Dec})$ be a public-key encryption scheme for one-bit messages with classical public key $PK$ and classical decryption key $DK$. The three algorithms may be quantum, and they make at most $T_1$, $T_2$ and $T_3$ queries to $F:X\to\{0,1\}^w$, with $T=T_1+T_2+T_3$. Let $\ell$ be such that $(PK,DK,C)$ takes at most $2^\ell$ values, or $(PK,DK)$ if $C$ is quantum. Let $B$ be a uniform bit, $C\leftarrow\mathrm{Enc}^F(PK,B)$ and $\varepsilon_F=\Pr[\mathrm{Dec}^F(DK,C)\ne B]$. For every $0<\delta<1$ there is an $\Eve$ with
\[
 \Pr[\Eve^F(PK,C)=B]\ge1-\varepsilon_F-\delta .
\]
If $C$ is classical, $\Eve$ is classical and makes a number of queries polynomial in $w(T_2+T_3)$, $\min(wT,\ell)$ and $1/\delta$. If $C$ is quantum, $\Eve$ makes this many classical queries followed by at most $2T_3$ quantum queries.
\end{corollary}

\begin{proof}
Use the scheme as a key agreement protocol. Alice runs $\mathrm{Gen}$, sends $M_A=PK$ and keeps $R=DK$. Bob picks $B$, sends $M_B=C$ and sets $K_B=B$. Let $\mathsf{Guess}$ be $\mathrm{Dec}$, stopped after $T_3$ queries. As in the proof of Theorem~\ref{thm:function-classical}, we apply Theorem~\ref{lem:hint} with $wT_2$ in place of $T_2$, with $Q=wT_3$ and with $A,A'\le1+\min\big(wT\log9,(\ell+1)\log2\big)$. For classical $C$, apply part~1 of Theorem~\ref{lem:hint}. For quantum $C$, apply part~2. There $\Eve$ runs $\mathrm{Dec}$ once with an oracle $F'$ that agrees with $F$ outside a list of bits she knows, and she answers each query to $F'$ with two queries to $F$, as explained in Section~\ref{sec:prelims}.
\end{proof}

The explicit bounds are those after Theorem~\ref{thm:function-classical}.

So query-bounded IND-CPA security fails whenever the decryption error is negligible and $w$ and $T$ are polynomial. The leading term $1-\varepsilon_F$ is optimal for $0\le\varepsilon_F\le1/2$. Take empty keys, encrypt $B$ as $B\oplus Z$ for an independent $Z\sim\operatorname{Bernoulli}(\varepsilon_F)$, and decrypt by returning the ciphertext. Even an eavesdropper who knows the whole oracle succeeds with probability at most $1-\varepsilon_F$.

For quantum ciphertexts, Cakan, Khurana and Tomer \cite{cakan2026impossibility} independently found an attack of the same form, with polynomially many classical queries followed by $O(T)$ quantum queries. The quantum queries cannot be removed, even when both keys are empty.

\begin{proposition}\label{prop:quantum-ct}
Let $F:\{0,1\}^{m+1}\to\{0,1\}$ be a random function with $m\ge1$, let $D_0$ and $D_1$ be the diagonal unitaries $D_c|x\rangle=(-1)^{F(cx)}|x\rangle$ on $m$ qubits, and let $W$ be the $m$-qubit Hadamard transform. Encrypt a bit $b$ with empty keys as $\rho_b=D_1WD_0W|b0^{m-1}\rangle$. Decryption by undoing the four unitaries is always correct and makes two quantum queries. But every eavesdropper that is given $\rho_b$ for a uniform $b$, makes at most $s$ classical queries to $F$, and may apply any quantum operation to $\rho_b$, guesses $b$ with probability at most $1/2+(s+1)^3/2^{m+1}$.
\end{proposition}

\begin{proof}
An execution of the eavesdropper is a sequence of query answers and measurement outcomes, ending with a guess. Given the sequence, her operations are fixed, so its probability is the probability that $F$ is consistent with the answers, times $\Tr(E\bar\rho_b)$ for a positive operator $E$ that depends only on the sequence. Here $\bar\rho_b$ is the mean of $\rho_b$ over the functions $F$ that are consistent with the answers.

Let $a$ and $d$ be the numbers of revealed values $F(0x)$ and $F(1x)$, so $a+d\le s$. The other values are uniform. After $D_0W$, the mean density matrix equals $I/2^m$ except in the off-diagonal entries between two revealed positions, which are at most $2^{-m}$ in absolute value. Conjugating by $W$ keeps $I/2^m$ and makes every entry of the difference at most $a(a-1)/2^{2m}$ in absolute value. Averaging over the unrevealed values $F(1x)$ keeps the diagonal and removes every off-diagonal entry except those between two revealed positions. The operator norm is at most the largest absolute row sum, so
\[
 \big\|\bar\rho_b-I/2^m\big\|_{\mathrm{op}}
 \le\max(1,d)\,a(a-1)/2^{2m}\le(s+1)^3/2^{2m}.
\]
Hence $\Tr(E\bar\rho_b)\le(1+(s+1)^3/2^m)\Tr(EI/2^m)$ for every sequence. Sum over the sequences that end with the guess $b$, and average over $b$. If the ciphertext were $I/2^m$, which does not depend on $b$, this sum would be the probability of guessing $b$ correctly, which is $1/2$. So the probability of guessing correctly is at most $(1+(s+1)^3/2^m)/2$.
\end{proof}

\section{Classical Simulation for Nearly Uniform Oracles}\label{sec:scalar}

Conditioning on a transcript changes the distribution of the oracle, and a classical simulation that works on uniformly random tables can fail on the conditioned ones. The next theorem gives a single randomized decision tree that has small error under every distribution that is close to uniform in relative entropy. The tree is based on the simulator of Blanc, Docter, Strassle and Tan \cite{blanc2026quantum}, which queries the entries with large expected query weight. The proof uses Theorem~\ref{thm:AA} to show that a quantum algorithm spreads its queries over many entries.

\begin{theorem}[Classical simulation for nearly uniform oracles]\label{lem:scalar}
Fix a list $S_0$ and let $U=U_{S_0}$. Let $A$ be a quantum algorithm with a fixed input that makes at most $t\ge1$ queries to a table and outputs one bit, and let $f(h)=\Pr[A^h=1]$. For every $B\ge0$ and $0<z<1$ there is a randomized decision tree of depth at most $C_1(t+1)^{18}(1+B)^{7/2}z^{-11}$, for an absolute constant $C_1$, whose probability $g(h)$ of outputting $1$ on table $h$ satisfies
\[
 \big|\E_{h\sim P}[f(h)]-\E_{h\sim P}[g(h)]\big|\le z
\]
for every distribution $P$ on tables that agree with $S_0$ and satisfy $\KL(P\|U)\le B$.
\end{theorem}

\begin{proof}
Let $p_{j,i}(h)$ be the query magnitudes of $A$. For a list $D$, let $a_i(D)=\E_{h\sim U_D}\big[\sum_jp_{j,i}(h)\big]$ be the expected query weight on entry $i$. Fix a threshold $\xi>0$ and a number $K$, chosen below.

\emph{The tree.} Starting from $D=S_0$, the tree repeatedly queries the first entry $i\notin D$ with $a_i(D)>\xi$ and adds it with its answer to $D$. When no such entry remains, it fills the entries outside $D$ with fresh uniform bits, runs $A$ on the resulting table, and outputs the result. It also stops and outputs $0$ once it has made $K$ queries.

\emph{Query weight is spread out at a leaf.} Let $D$ be a list at which no entry outside $D$ has $a_i(D)>\xi$, and let $Y$ be the set of entries outside $D$. All expectations in this step are over $h\sim U_D$. Fix a query $j$ and signs $\sigma\in\{\pm1\}^Y$, and let $a(h)=\sum_{i\in Y}\sigma_ip_{j,i}(h)$. This is the expectation of the operator $\sum_{i\in Y}\sigma_i\Pi_i$, of norm at most $1$, in the state $\psi_j(h)$, so $a(h)\in[-1,1]$. The amplitudes of $\psi_j(h)$ are polynomials of degree at most $t$ in the entries \cite{beals2001quantum}, so $a$ has degree at most $2t$. Let $h^{\oplus i}$ be $h$ with entry $i$ flipped. By Lemma~\ref{lem:hybrid} applied to the first $j-1$ queries, $\|\psi_j(h)-\psi_j(h^{\oplus i})\|\le2\sum_{l<j}\sqrt{p_{l,i}(h)}$, so $|a(h)-a(h^{\oplus i})|\le4\sum_{l<j}\sqrt{p_{l,i}(h)}$. The function $\tilde a=(1+a)/2$ takes values in $[0,1]$, and by the Cauchy--Schwarz inequality and the choice of $D$,
\[
 \Inf_i(\tilde a)=\tfrac14\E\big[(a(h)-a(h^{\oplus i}))^2\big]
 \le4t\,\E\Big[\sum_lp_{l,i}(h)\Big]\le4t\xi
 \qquad(i\in Y).
\]
Theorem~\ref{thm:AA} with degree $2t$ gives $\Var(a)=4\Var(\tilde a)\le4\big(256\,t^7\xi/c_0\big)^{2/5}$, and this also holds when $\Var(a)=0$. Averaging $\Var(a)$ over uniform signs $\sigma$ cancels the cross terms and leaves $\sum_{i\in Y}\Var(p_{j,i})$. Every mean $\E[p_{j,i}]$ with $i\in Y$ is at most $\xi$, and these means sum to at most $1$, so
\begin{equation}\label{eq:spread}
 \E\Big[\sum_{i\in Y}p_{j,i}(h)^2\Big]
 =\sum_{i\in Y}\Big(\E[p_{j,i}]^2+\Var(p_{j,i})\Big)
 \le\kappa:=\xi+4\big(256\,t^7\xi/c_0\big)^{2/5}.
\end{equation}

\emph{Error at a leaf.} Let $P$ be as in the theorem, let $D$ be a leaf that the tree reaches with positive probability under $P$, and let $P_D$ be $P$ conditioned on agreeing with $D$, with $b_D=\KL(P_D\|U_D)$. The tree outputs $1$ at $D$ with probability $\E_{U_D}[f]$, so its error at $D$ is $\big|\E_{U_D}[f]-\E_{P_D}[f]\big|$. Draw $\widetilde H\sim U_D$, and couple it with $H^*\sim P_D$ one entry at a time. Given the entries of $H^*$ drawn so far, let $p_i$ be the conditional probability that $H^*_i=0$, and couple $H^*_i$ with the uniform bit $\widetilde H_i$ maximally. Then the two bits differ with probability $0$ for one value of $\widetilde H_i$ and $2|p_i-1/2|$ for the other. Let $d_i=\Pr[H^*_i\ne\widetilde H_i\mid\widetilde H]$. Since $\widetilde H_i$ is uniform and independent of the entries of $H^*$ drawn before it, Jensen's inequality, Pinsker's inequality for bits and the chain rule give
\[
 \sum_i\E\big[d_i^2\big]\le\sum_i2\,\E\big[(p_i-1/2)^2\big]\le b_D .
\]
By the Cauchy--Schwarz inequality and \eqref{eq:spread}, the expected query magnitude of the $j$-th query of $A$ on $\widetilde H$, on the entries where $\widetilde H$ and $H^*$ differ, is $\E\big[\sum_ip_{j,i}(\widetilde H)\,d_i\big]\le\sqrt{\kappa\,b_D}$. By Lemma~\ref{lem:hybrid} and Jensen's inequality, the error at $D$ is at most $4t(\kappa\,b_D)^{1/4}$. By the chain rule, the leaf reached under $P$ satisfies $\E[b_D]\le\KL(P\|U)\le B$, so by Jensen's inequality the tree without the limit of $K$ queries has error at most $4t(\kappa B)^{1/4}$. Let $h_0=(z/(8(t+1)))^4/(1+B)$ and
\[
 \xi=\min\Big\{\frac{h_0}2,\ \frac{c_0}{256\,t^7}\Big(\frac{h_0}8\Big)^{5/2}\Big\}.
\]
Then $\kappa\le h_0$, and this error is at most $z/2$.

\emph{The query limit.} Let $\Psi(D)=\sum_{i\notin D}a_i(D)\le t$. When the tree queries entry $i$, the mean of $\Psi$ over the answer under $U_D$ drops by $a_i(D)>\xi$, because the other terms keep their mean. So under $U_D$, the value of $\Psi$ plus $\xi$ times the number of queries made from $D$ on is a supermartingale, and since $\Psi\ge0$, the expected number of further queries from every list $D$ is at most $t/\xi$. By Markov's inequality, applied to consecutive blocks of $\lceil2t/\xi\rceil$ queries, the tree makes at least $r\lceil2t/\xi\rceil$ queries with probability at most $2^{-r}$ under $U$. For an event $E$ with $U(E)\le2^{-r}$, the data processing inequality gives $B\ge\KL(P\|U)\ge P(E)\,r\log2-\log2$. With $r=\lceil2(B+\log2)/(z\log2)\rceil$ and $K=r\lceil2t/\xi\rceil$, the limit changes the output with probability at most $z/2$ under $P$. The total error is at most $z$, and $K\le C_1(t+1)^{18}(1+B)^{7/2}z^{-11}$. The tree depends only on $A$, $S_0$, $B$ and $z$.
\end{proof}

\begin{remark}\label{rem:strong}
Theorem~\ref{lem:scalar} also gives a simulation whose error exceeds $z$ only on a small fraction of tables. The tree in the proof chooses its queries deterministically, and at a leaf $D$ it outputs $1$ with probability $\E_{U_D}[f]$, or $0$ at the query limit. So $g(h)$ is determined by the answers to its queries. Let $G$ be the set of tables $h$ with $g(h)>f(h)+z$. The distribution $U$ conditioned on $G$ has relative entropy $\log(1/U(G))$ with respect to $U$, and under it the mean of $g-f$ exceeds $z$. So the theorem forces $U(G)<e^{-B}$, and the same holds for the tables with $f(h)>g(h)+z$. With $B=\log(2/\delta)$, the tree therefore has depth $C_1(t+1)^{18}(1+\log(2/\delta))^{7/2}z^{-11}$, and its queries determine $f(h)$ within $z$ for all tables $h\sim U$ except a $\delta$ fraction. This is the strong simulation that Blanc, Docter, Strassle and Tan asked for \cite{blanc2026quantum}, which Cakan, Khurana and Tomer \cite{cakan2026impossibility} prove with a number of queries polynomial in $t$, $1/z$ and $\log(1/\delta)$. Conversely, their strong simulation implies Theorem~\ref{lem:scalar} up to polynomial factors. Run it with the entries of $S_0$ fixed, additive error $z/2$ and $\log(1/\delta)=2(B+\log2)/z$, and output $1$ with probability equal to its estimate, which we may take to lie in $[0,1]$. By the data processing inequality, every $P$ with $\KL(P\|U)\le B$ puts probability at most $(B+\log2)/\log(1/\delta)=z/2$ on the tables where the estimate fails, so the error is at most $z$.
\end{remark}

\section{Guessing Without Private Information}\label{sec:hint}

We prove Theorem~\ref{lem:hint} following the outline of Section~\ref{sec:overview-qpke}. Fix $\delta$, and let
\[
 t=T_2+2Q+1,\qquad \eta=\frac\delta8,\qquad B_0=\frac A\eta,\qquad
 \beta=\Big(\frac{\eta}{8(t+1)}\Big)^2,\qquad
 C_0=\frac{2kA}{\eta^2\beta},\qquad L=\Big\lceil\frac{C_0}{\eta}\Big\rceil,
\]
where $k$ is the depth that Theorem~\ref{lem:scalar} gives for at most $t$ queries, relative entropy $B_0$ and error $\eta/4$.

\subsection{Building the Substitute List}
The analysis uses an \emph{observer} who knows $M_A$ and $R$ and makes classical queries to $H$. The observer and $\Eve$ together build a \emph{substitute list} $S$, which contains the entries queried so far by either of them, with their answers, in the order of the queries and marked by who queried them. We write $V$ for the part of $S$ queried by $\Eve$, so that $(M_A,V)$ is her view. Every choice of a query below is a function of $(M_A,R)$ and of the answers so far. So the distribution $P_S$ of $H$ given $(M_A,R,S)$ is the distribution of $H$ given $(M_A,R)$, conditioned on agreeing with $S$. Since $S$ lists the queries in order and marks who made them, $(M_A,R,S)$ also determines the whole process so far, including whether the list has been flagged. Let
\[
 \Phi(S)=\KL\big(P_S\,\big\|\,U_S\big).
\]
The process alternates between the observer and $\Eve$, starting with the observer.
\begin{itemize}
\item \emph{Observer.} If $\Phi(S)>B_0$, she flags the list, and from then on she makes no queries. Otherwise, if some deterministic decision tree $C$ of depth at most $k$ with one output bit satisfies $\big|\Pr_{P_S}[C=1]-\Pr_{U_S}[C=1]\big|>\eta/2$, she runs the first such $C$ on $H$, in a fixed order of the trees, adds its queries to $S$, and repeats. If there is no such $C$, she pauses.
\item \emph{$\Eve$.} If some entry $x$ outside $V$ satisfies $\Pr[x\in S\mid M_A,V]>\beta$, she queries the first such $x$ and adds it to $S$ and $V$, and the observer continues. Otherwise the process ends. The process also ends, and is \emph{cut off}, once $\Eve$ has made $L$ queries.
\end{itemize}
Here $\Pr[x\in S\mid M_A,V]$ is the probability, given $\Eve$'s view at this point, that $x$ is in $S$ at this point. The observer decides what to do from $(M_A,R,S)$ without queries, and $\Eve$ decides from $(M_A,V)$. Since $\Eve$ knows the protocol, she can compute the probabilities she needs offline, and carry out her part of the process without knowing $R$ or the observer's queries. The observer appears only in the analysis.

\begin{lemma}\label{cl:observer}
The process has the following properties.
\begin{enumerate}
\item The list is flagged with probability at most $\eta$.
\item The observer makes at most $2kA/\eta^2$ queries in expectation.
\item The process is cut off with probability at most $\eta$. If it is not cut off, then at the end every entry $x$ outside $V$ satisfies $\Pr[x\in S\mid M_A,V]\le\beta$.
\item Suppose that the observer has paused at $S$ without flagging. Let $D$ be a quantum algorithm that makes at most $t$ queries and outputs one bit, and whose input consists of $(M_A,R,S)$ and of randomness that is independent of $H$ given $(M_A,R,S)$. Then the probabilities that $D$ outputs $1$ under $P_S$ and under $U_S$ differ by at most $\eta$.
\end{enumerate}
\end{lemma}

\begin{proof}
When an entry $x$, chosen as a function of $(M_A,R,S)$, is added to the list, the chain rule for relative entropy gives
\[
 \E\big[\Phi(S_{\mathrm{new}})\,\big|\,M_A,R,S\big]
 =\Phi(S)-\KL\big(P_S(H_x)\,\big\|\,\mathrm{uniform}\big),
\]
where $P_S(H_x)$ is the distribution of $H_x$ under $P_S$, and the last term is $0$ when $x$ is already in $S$. So $\Phi$ is a nonnegative supermartingale, with initial mean $\E[\Phi(\emptyset)]=I(H;M_A,R)\le A$.

Item~1 follows from Ville's inequality, since $A/B_0=\eta$. For item~2, suppose that the observer runs a tree $C$ at $S$. The output of $C$ is a function of its answers, so the distributions of its answers under $P_S$ and $U_S$ are more than $\eta/2$ apart in total variation. Applying the identity above to each query of $C$, together with Pinsker's inequality, shows that $C$ lowers the conditional mean of $\Phi$ by more than $\eta^2/2$. So $\Phi$ plus $\eta^2/2$ times the number of trees run so far is a supermartingale. Since $\Phi\ge0$, the observer runs at most $2A/\eta^2$ trees in expectation, each with at most $k$ queries.

For item~3, let $x_j$ be $\Eve$'s $j$-th query, and let $S_j$ and $V_j$ be the list and her part of it just before this query. Since $x_j\notin V_j$, it can lie in $S_j$ only if the observer queried it, and different $j$ give different entries. So the number of $j$ with $x_j\in S_j$ is at most the number of the observer's queries. Since $\Pr[x_j\in S_j\mid M_A,V_j]>\beta$ for each of her queries,
\[
 \beta\,\E[\text{number of queries of }\Eve]
 \le\E\big[|\{j: x_j\in S_j\}|\big]\le\frac{2kA}{\eta^2}.
\]
So $\Eve$ makes at most $C_0$ queries in expectation, and by Markov's inequality she reaches $L$ queries with probability at most $\eta$. The second statement of item~3 is the rule by which the process ends.

For item~4, fix the extra randomness. Then $D$ is an algorithm with a fixed input, and $\KL(P_S\|U_S)=\Phi(S)\le B_0$. Theorem~\ref{lem:scalar} with the list $S$ gives a randomized decision tree of depth at most $k$ whose probability of outputting $1$ is within $\eta/4$ of that of $D$, both under $P_S$ and under $U_S$. For each value of its coins it is a deterministic tree of depth at most $k$, whose output probabilities under $P_S$ and $U_S$ differ by at most $\eta/2$, because the observer paused. So the output probabilities of $D$ under $P_S$ and $U_S$ differ by at most $\eta/4+\eta/2+\eta/4=\eta$. Since the extra randomness is independent of $H$ given $(M_A,R,S)$, averaging over it proves item~4.
\end{proof}

\subsection{The Attack}
Let $\Eve_{\mathrm q}$ be the following algorithm, which is given $M_A$ and $M_B$.
\begin{enumerate}
\item Carry out $\Eve$'s part of the process that builds $S$. If it is cut off, output $0$.
\item Sample $(R',S')$ from the distribution of $(R,S)$ given $(M_A,V)$, where $S$ is the list at the end of the process.
\item Run $\mathsf{Guess}$ on $(M_A,R',M_B)$ with oracle $H[S']$, and output its bit.
\end{enumerate}
Steps~1 and~2 make only classical queries and do not use $M_B$, so we may assume that they happen before Bob runs. A query to $H[S']$ costs two queries to $H$, so step~3 makes at most $2Q$ queries. We write $P_{S'}$ for the distribution of $H$ given $(M_A,R,S)=(M_A,R',S')$.

\begin{lemma}\label{cl:hybrids}
$\Pr[\Eve_{\mathrm q}\ne K_B]\le\varepsilon+5\eta+8t\sqrt\beta$.
\end{lemma}

\begin{proof}
By item~3 of Lemma~\ref{cl:observer}, the process is cut off with probability at most $\eta$. Fix a value of $(M_A,V)$ at which it is not cut off. Then $(R,S)$ and $(R',S')$ are independent and identically distributed, both $S$ and $S'$ contain $V$, and every entry outside $V$ lies in $S$, and in $S'$, with probability at most $\beta$. Consider the following five experiments. In each, one table $X$ is drawn, Bob runs on $M_A$ with the oracle shown and outputs $(M_B,K_B)$, and $\mathsf{Guess}$ runs on $(M_A,R',M_B)$ with the oracle shown. We bound how much the probability that their bits differ changes from one experiment to the next.
\[
\begin{array}{c|c|c|c|c}
 \text{hybrid} & X\text{ drawn from} & \text{Bob's oracle}
   & \text{oracle of }\mathsf{Guess} & \text{cost of the change}\\ \hline
 0 & P_S & X & X[S'] & \\
 1 & U_S & X & X[S'] & 2\eta\\
 2 & U_V & X & X[S'] & 4t\sqrt\beta\\
 3 & U_V & X[S'] & X[S'] & 4t\sqrt\beta\\
 4 & P_{S'} & X & X & 2\eta
\end{array}
\]
Hybrid~0 is the run of $\Eve_{\mathrm q}$. Indeed, $V$ is part of $S$ and $(R',S')$ is sampled with fresh randomness given $(M_A,V)$, so given $(M_A,R,S,R',S')$ the table $H$ has distribution $P_S$. Also, given $(H,M_A)$, Bob's run is independent of $R$, of the list and of $(R',S')$. In hybrid~4, $(M_A,R',S',X)$ has the distribution of $(M_A,R,S,H)$ given $(M_A,V)$, and Bob and $\mathsf{Guess}$ run as in the honest experiment. So the disagreement probability in hybrid~4 is that of the honest experiment given $(M_A,V)$. Summing over the values of $(M_A,V)$ at which the process is not cut off, each weighted by its probability, gives at most $\varepsilon$. We bound the cost of each change below in the same way, as such a weighted sum.

\emph{Hybrids $0\to1$ and $3\to4$.} In hybrids~0 and~1, the algorithm that runs Bob and then $\mathsf{Guess}$, with the oracles shown, and outputs $1$ when their bits differ, makes at most $T_2+2Q\le t$ queries to $X$. Its input is $(M_A,R,S)$ together with $(R',S')$ and fresh randomness, which are independent of $H$ given $(M_A,R,S)$. At the end of the process the observer has paused or flagged. By item~4 of Lemma~\ref{cl:observer} in the first case, and item~1 for the second, the change costs at most $2\eta$ in expectation. In hybrid~3, $X[S']$ has distribution $U_{S'}$, since $X\sim U_V$ and $S'$ contains $V$. So hybrids~3 and~4 run the honest Bob and $\mathsf{Guess}$, with at most $T_2+Q\le t$ queries and input $(M_A,R',S')$, on a table drawn from $U_{S'}$ and from $P_{S'}$. Since $(M_A,R',S')$ has the distribution of $(M_A,R,S)$ given $(M_A,V)$, the same argument bounds this change by $2\eta$ in expectation.

\emph{Hybrids $1\to2$.} Draw $X_2\sim U_V$ and let $X_1=X_2[S]$, which has distribution $U_S$. The two hybrids run the same algorithm, with at most $t$ queries, on $X_1$ and on $X_2$. These tables differ only on the set $Y$ of entries of $S$ outside $V$. Given $(M_A,V)$, the set $Y$ is independent of $X_2$ and of the input $(M_A,R',S')$ of the algorithm, and every entry lies in $Y$ with probability at most $\beta$. Corollary~\ref{cor:rare} bounds the change by $4t\sqrt\beta$.

\emph{Hybrids $2\to3$.} Only Bob's oracle changes, from $X$ to $X[S']$, and these differ only on the set $Y'$ of entries of $S'$ outside $V$. Given $(M_A,V)$, the set $Y'$ is independent of $X$ and of Bob's input, and every entry lies in $Y'$ with probability at most $\beta$. Corollary~\ref{cor:rare} does not apply directly, since the input $S'$ of $\mathsf{Guess}$ is correlated with $Y'$. But Bob's query magnitudes depend only on $M_A$ and $X$, which are independent of $Y'$ given $(M_A,V)$. So, as in the proof of Corollary~\ref{cor:rare}, Lemma~\ref{lem:hybrid} applied to Bob shows that his final state changes by at most $2T_2\sqrt\beta$ in expectation. For fixed $(R',S',X)$, what follows Bob's run is the same operation in both hybrids, so the disagreement probability changes by at most $4T_2\sqrt\beta\le4t\sqrt\beta$.

Adding these four costs to the probability that the process is cut off, which is at most $\eta$, proves the lemma.
\end{proof}

\subsection{Putting Things Together}
\paragraph{Classical replies.}
Now let $M_B$ be classical. The final $\Eve$ runs steps~1 and~2 of $\Eve_{\mathrm q}$, which make only classical queries. For step~3, let $A_{R',S'}$ be the algorithm that, with oracle access to a table $h$, runs $\mathsf{Guess}$ on $(M_A,R',M_B)$ with oracle $h[S']$ and outputs its bit. It makes at most $2Q\le t$ queries to $h$. $\Eve$ applies Theorem~\ref{lem:scalar} to $A_{R',S'}$ with the list $V$, relative entropy $B_1=A'/\eta$ and error $\eta$, runs the resulting tree on $H$, and outputs its bit.

To bound the cost of this replacement, fix $(M_A,M_B,V,R',S')$ for a process that is not cut off, and a value $b$ of $K_B$. Since $(R',S')$ is sampled with fresh randomness given $(M_A,V)$, the distribution of $H$ given these values and $K_B=b$ is $P_b=P_{H\mid M_A,M_B,K_B=b,V}$. If $\KL(P_b\|U_V)\le B_1$, the tree changes the probability of outputting $1-b$ by at most $\eta$. So the replacement costs at most $\eta+\Pr\big[\KL(P_{K_B}\|U_V)>B_1\big]$. Given $(M_A,M_B,K_B)$, the queries of step~1 form a decision tree on $H$, since they are chosen from $(M_A,V)$. By the chain rule,
\[
 \E\big[\KL(P_{K_B}\|U_V)\big]
 \le\E\big[\KL\big(P_{H\mid M_A,M_B,K_B}\,\big\|\,U\big)\big]
 =I(H;M_A,M_B,K_B)<A' ,
\]
and by Markov's inequality the replacement costs at most $2\eta$. Together with Lemma~\ref{cl:hybrids}, $\Eve$ outputs $K_B$ except with probability at most $\varepsilon+7\eta+8t\sqrt\beta<\varepsilon+8\eta=\varepsilon+\delta$, since $8t\sqrt\beta<\eta$.

\paragraph{Quantum replies.}
If $M_B$ is a quantum register, $\Eve_{\mathrm q}$ is still defined, since steps~1 and~2 do not use $M_B$ and step~3 runs $\mathsf{Guess}$ on the register $M_B$. The proof of Lemma~\ref{cl:hybrids} applies without change. In each hybrid, Bob passes the register $M_B$ to $\mathsf{Guess}$, and the two together still form one quantum algorithm with at most $t$ queries and one output bit. In the change from hybrid~2 to hybrid~3, Bob's final state now includes $M_B$. So $\Eve_{\mathrm q}$ outputs $K_B$ except with probability at most $\varepsilon+5\eta+8t\sqrt\beta<\varepsilon+\delta$. It makes at most $L$ classical queries and then runs $\mathsf{Guess}$ once with the oracle $H[S']$, as part~2 of Theorem~\ref{lem:hint} states.

\paragraph{Number of queries.}\label{sec:queries}
By Theorem~\ref{lem:scalar} and $1+B_0\le2A/\eta$, we have $k=O\big((t+1)^{18}A^{7/2}\eta^{-29/2}\big)$, so step~1 makes at most $L=O\big((t+1)^{20}A^{9/2}\eta^{-39/2}\big)$ queries. Since $1+B_1\le2A'/\eta$, the tree in the classical attack has depth $O\big((t+1)^{18}A'^{7/2}\eta^{-29/2}\big)$. With $t+1\le2(T_2+Q+1)$ and $\eta=\delta/8$, the classical $\Eve$ of part~1 makes
\[
 O\big((T_2+Q+1)^{20}\,(A^{9/2}+A'^{7/2})\,\delta^{-20}\big)
\]
queries, and the $\Eve$ of part~2 makes $O\big((T_2+Q+1)^{20}A^{9/2}\delta^{-20}\big)$ classical queries.

%% file: KA.tex
\section{Quantum Memory}\label{sec:quantum-memory}

We now let Alice keep a quantum register between rounds, in addition to a classical string $R$. Theorem~\ref{lem:hint} still applies when a state that serves Alice's second stage as well as her register does can be prepared with few queries from a short classical description. Let $\mathcal C$ be a finite set of quantum algorithms. Each $C\in\mathcal C$ is given $(M_A,R)$, makes at most $Q'$ queries, and outputs a state of Alice's register. We write $C^f(m,r)$ for this state when the input is $(m,r)$ and the oracle is $f$.

\begin{theorem}[Quantum memory with a short description]\label{thm:description}
Let $F:X\to\{0,1\}^w$ be a uniformly random function, and suppose that Alice keeps a classical string $R$ and a quantum register between rounds. Let $0<\alpha\le1$ and $0\le u<1$. Suppose that for every table $f$ and every value $(m,r)$ of $(M_A,R)$ of positive probability, the state of the register given $(f,m,r)$ is
\[
 \rho_{f,m,r}=\alpha\,\sigma_{f,m,r}+(1-\alpha)\,\tau_{f,m,r},
\]
where $\tau_{f,m,r}$ is any state and $\sigma_{f,m,r}$ is a mixture of states, each within trace distance $u$ of $C^f(m,r)$ for some $C\in\mathcal C$. Then for every $0<\delta<1$ there is a classical $\Eve$ that is given $(M_A,M_B)$, makes a number of queries polynomial in $w(T+Q')$, $\log|\mathcal C|$ and $1/\delta$, and outputs a bit $\widehat K$ with
\[
 \Pr[\widehat K\ne K_B]\le\frac{\varepsilon_F}\alpha+u+\delta,\qquad
 \Pr[\widehat K\ne K_A]\le\Big(1+\frac1\alpha\Big)\varepsilon_F+u+\delta .
\]
\end{theorem}

Explicitly, $\Eve$ makes $O\big((w(T_2+T_3+Q')+1)^{20}(wT+\log|\mathcal C|+1)^{9/2}\delta^{-20}\big)$ queries.

\begin{proof}
Fix a table $f$ and a value $(m,r)$. Let Alice's second stage be stopped after $T_3$ queries, which does not change honest runs. If it starts from $r$, Bob's reply and a state $\omega$ of the register, it disagrees with Bob with some probability $d(\omega)$. Given $(f,m)$, Bob's reply and bit are independent of Alice's memory, so
\[
 d(\omega)=\sum_{\ell,k}\Pr[\text{Bob outputs }(\ell,k)\mid f,m]\,
 \Tr\big(E_{\ell}^{1-k}\,\omega\big)=\Tr(E\,\omega),
\]
where $E^a_\ell$ is the POVM element for output $a$ of the second stage on reply $\ell$, and $0\le E\le I$. Since $d$ is linear and $d(\tau_{f,m,r})\ge0$, some state $\phi$ in the mixture $\sigma_{f,m,r}$ satisfies $d(\phi)\le d(\sigma_{f,m,r})\le d(\rho_{f,m,r})/\alpha$. Some $C\in\mathcal C$ has $C^f(m,r)$ within trace distance $u$ of $\phi$, and then $d(C^f(m,r))\le d(\phi)+u$. Let $J$ be the first $C\in\mathcal C$, in a fixed order, that minimizes $d(C^f(m,r))$.

Let $\mathsf{Guess}$ be the algorithm that is given $(M_A,R,J,M_B)$, runs $J$ on $(M_A,R)$, and then runs Alice's second stage on $R$, the resulting state and $M_B$. It makes at most $w(T_3+Q')$ bit queries. Since $\E[d(\rho_{F,M_A,R})]=\varepsilon_F$, it outputs $K_B$ except with probability at most $\varepsilon_F/\alpha+u$. The string $(R,J)$ depends only on $F$, $M_A$ and Alice's first stage, as Theorem~\ref{lem:hint} requires. By Lemma~\ref{lem:info}, $A=1+I(H;M_A,R,J)\le1+wT\log9+\log|\mathcal C|$ and $A'\le1+wT\log9$. Part~1 of Theorem~\ref{lem:hint}, with $wT_2$ in place of $T_2$ and with $Q=w(T_3+Q')$, gives the bound for $K_B$, and adding $\Pr[K_A\ne K_B]=\varepsilon_F$ gives the bound for $K_A$.
\end{proof}

\paragraph{Quantum ciphertexts.}
The proof uses that Bob's reply is classical only to make $\Eve$ classical at the end. If the reply is a quantum register, then given $(f,m)$ the joint state of Bob's outputs and Alice's register is still a product state, so $d(\omega)=\Tr(E\,\omega)$ is still linear in $\omega$, and part~2 of Theorem~\ref{lem:hint} applies instead of part~1. So consider public-key encryption with a classical public key, quantum ciphertexts, and a quantum decryption key that satisfies the assumption of the theorem, for example a key with a fully separable part of weight $\alpha$ or a key of $O(\log(wT))$ qubits. There is an $\Eve$ that recovers the plaintext with probability at least $1-\varepsilon_F/\alpha-u-\delta$. She makes a number of classical queries polynomial in $w(T+Q')$, $\log|\mathcal C|$ and $1/\delta$, followed by at most $2(T_3+Q')$ quantum queries, where $T_3$ is the number of queries of decryption. Cakan, Khurana and Tomer \cite{cakan2026impossibility} need the decryption key to be classical.

The register may have any number of qubits and any entanglement. They enter only through $\mathcal C$, $Q'$, $\alpha$ and $u$. In the examples below, $a$ is the number of qubits of the register. We use two facts about pure states: a Euclidean $u$-net of the unit sphere of $\mathbb C^D$ with at most $(1+2/u)^{2D}$ points exists, and the trace distance between two pure states is at most the Euclidean distance between their unit vectors.
\begin{itemize}
\item \emph{Classical memory.} With an empty register, $\mathcal C$ has a single member, $\alpha=1$ and $u=0$. This recovers Theorem~\ref{thm:function-classical}, with $wT$ in place of $\min(wT,\ell)$.

\item \emph{Separable memory.} Suppose the register state has a fully separable part of weight $\alpha$. Since every separable state is a mixture of pure product states, we can let $\mathcal C$ consist of the products of $a$ points of a $(u/a)$-net of pure qubit states. Replacing one factor at a time shows that every pure product state is within trace distance $u$ of a member of $\mathcal C$. So $Q'=0$ and $\log|\mathcal C|\le4a\log(1+2a/u)$. With $u=\delta$, $\Eve$ makes a number of queries polynomial in $wT$, $a$ and $1/\delta$, and guesses $K_A$ except with probability $(1+1/\alpha)\varepsilon_F+2\delta$.
\item \emph{A small register.} Suppose the register has dimension $D=2^a$, with arbitrary entanglement. Let $\mathcal C$ be a $u$-net of the unit sphere of $\mathbb C^D$. Then $\alpha=1$, $Q'=0$ and $\log|\mathcal C|\le2D\log(1+2/u)$. With $u=\delta$, $\Eve$ makes a number of queries polynomial in $wT$, $D$ and $1/\delta$, and guesses $K_A$ except with probability $2\varepsilon_F+2\delta$. This is polynomial when $a=O(\log(wT))$.
\item \emph{States prepared by small oracle circuits.} Let $\mathcal C$ consist of the circuits on at most $b$ qubits with at most $S$ gates, each gate taken from a fixed finite gate set $\mathcal G$ or a query to $F$. Then $Q'\le S$ and $\log|\mathcal C|=O\big(S\log|\mathcal G|+S(\log|X|+w)\log b\big)$. This covers every register state that Alice could prepare after sending $M_A$ with a short circuit and few queries, even highly entangled ones.
\end{itemize}

The last example includes the phase state $\psi_f=2^{-n/2}\sum_x(-1)^{f(x)_1}|x\rangle$ for $X=\{0,1\}^n$, where $f(x)_1$ is the first output bit, which one query prepares. It shows why the theorem uses re-preparation rather than a version of the substitute list for quantum memory. The algorithm that queries $F$ once to remove the phases of $\psi_F$ and measures in the Hadamard basis outputs $0$ with probability $1$. If the bits $f(x)_1$ outside a set $S$ of points are replaced by fresh uniform bits, it outputs $0$ with probability at most $(|S|/2^n)^2+2^{-n}$ in expectation. So no polynomial number of classical queries makes the rest of the oracle look independent of the memory.

\paragraph{The general case.}
We do not know whether the theorem covers memory that is left behind by an unlikely measurement outcome. For example, Alice's first stage may query $F$ on a uniform superposition, measure the answer $y$ and send it, and keep the uniform superposition over the preimages of $y$. When $y$ is long and has exponentially many preimages, the preimages cannot be listed, and preparing the state from scratch would let us find a preimage of $y$, which needs many queries. Section~\ref{sec:open} discusses this case.

%% file: Permutations.tex
\section{Random Permutations}\label{sec:perm}

In this section the oracle is a uniformly random permutation $\pi$ of $\{0,1\}^n$ with forward queries. The entries of a permutation are not independent, so instead of adapting the proofs, we run the same protocol with a uniformly random function $F:\{0,1\}^n\to\{0,1\}^n$ and switch at the end. On a function, the honest parties may make more than $T$ queries, since this bound is promised only on permutations. So we stop each stage after $T$ queries, which does not change runs on permutations and gives at most $3T$ queries on every table. We write $\varepsilon_F$ and $\varepsilon_\pi$ for the disagreement probabilities of this protocol under $F$ and under $\pi$.

By Zhandry's switching bound \cite{zhandry2015note}, there is an absolute constant $C_{\mathrm{sw}}$ such that for every quantum algorithm $A$ that makes at most $t$ forward queries and outputs one bit,
\[
 \big|\Pr[A^F=1]-\Pr[A^\pi=1]\big|\le\Delta_t:=\frac{C_{\mathrm{sw}}(t+1)^3}{2^n}.
\]

\begin{lemma}[Transfer]\label{lem:transfer}
Let $\Eve$ be an algorithm that is given $(M_A,M_B)$ and makes at most $s$ queries, and suppose that $\Pr_F[\Eve\ne K_B]\le a\,\varepsilon_F+\gamma$ for some $a,\gamma\ge0$. Then
\[
 \Pr_\pi[\Eve\ne K_B]\le a\,\varepsilon_\pi+\gamma+(1+a)\,\Delta_{3T+s}.
\]
\end{lemma}

\begin{proof}
The algorithm that runs the stopped protocol and outputs $1$ when $K_A\ne K_B$ makes at most $3T$ queries, so $|\varepsilon_F-\varepsilon_\pi|\le\Delta_{3T}$. The algorithm that runs Alice's first stage and Bob, then runs $\Eve$ on the transcript, and outputs $1$ when her bit differs from $K_B$, makes at most $2T+s$ queries. So $\Pr_\pi[\Eve\ne K_B]\le\Pr_F[\Eve\ne K_B]+\Delta_{2T+s}$, and the lemma follows.
\end{proof}

Both comparisons switch an entire experiment, in which the algorithm generates the transcript itself. So we never need to switch conditioned on a transcript, which may be rare.

\begin{corollary}[Random permutations]\label{cor:perm}
Let $0<\delta<1$.
\begin{enumerate}
\item If Alice keeps a classical string between rounds, there is a classical $\Eve$ that is given $(M_A,M_B)$, makes a number of queries polynomial in $nT$ and $1/\delta$, and outputs a bit $\widehat K$ with $\Pr[\widehat K\ne K_B]\le\varepsilon_\pi+\delta$ and $\Pr[\widehat K\ne K_A]\le2\varepsilon_\pi+\delta$.
\item For a public-key encryption scheme as in Corollary~\ref{cor:qpke}, with oracle $\pi$ and decryption error $\varepsilon_\pi$, there is an $\Eve$ with $\Pr[\Eve^\pi(PK,C)=B]\ge1-\varepsilon_\pi-\delta$. If $C$ is classical, $\Eve$ is classical and makes a number of queries polynomial in $nT$ and $1/\delta$. If $C$ is quantum, $\Eve$ makes this many classical queries followed by at most $2T$ quantum queries.
\item Suppose that the stopped protocol on $F$ satisfies the assumption of Theorem~\ref{thm:description}, for every table $f$. Then there is a classical $\Eve$ that is given $(M_A,M_B)$, makes a number of queries polynomial in $n(T+Q')$, $\log|\mathcal C|$, $1/\alpha$ and $1/\delta$, and outputs a bit $\widehat K$ with $\Pr[\widehat K\ne K_B]\le\varepsilon_\pi/\alpha+u+\delta$ and $\Pr[\widehat K\ne K_A]\le(1+1/\alpha)\varepsilon_\pi+u+\delta$.
\end{enumerate}
\end{corollary}

\begin{proof}
Apply Theorem~\ref{thm:function-classical}, Corollary~\ref{cor:qpke} or Theorem~\ref{thm:description} to the stopped protocol on $F$, with $w=n$, with $3T$ in place of $T$ and with $\delta/3$ in place of $\delta$. This gives an $\Eve$ with $s$ queries, polynomial in the stated parameters, such that $\Pr_F[\Eve\ne K_B]\le a\,\varepsilon_F+\gamma$. Here $a=1$ and $\gamma=\delta/3$ in cases~1 and~2, where $K_B$ is the plaintext $B$ in case~2, and $a=1/\alpha$ and $\gamma=u+\delta/3$ in case~3. In case~2 with quantum ciphertexts, the quantum queries of $\Eve$ come from one run of the stopped decryption algorithm, so there are at most $2T$ of them.

If $(1+a)\Delta_{3T+s}\le2\delta/3$, Lemma~\ref{lem:transfer} gives $\Pr_\pi[\Eve\ne K_B]\le a\,\varepsilon_\pi+\gamma+2\delta/3$. Otherwise $2^n<3(1+a)C_{\mathrm{sw}}(3T+s+1)^3/(2\delta)$, and $\Eve$ queries the whole permutation instead. Given $\pi$ and $M_A$, she draws Alice's memory from its distribution given $(\pi,M_A)$ and runs Alice's second stage on it and $M_B$, or decryption in case~2, answering its queries from $\pi$. When $M_B$ is classical, she does this classically, by computing the output distribution offline. Given $(\pi,M_A)$, Bob's run is independent of Alice's memory, so she outputs $K_B$ except with probability $\varepsilon_\pi$. In both cases, adding $\Pr[K_A\ne K_B]=\varepsilon_\pi$ gives the bounds for $K_A$.
\end{proof}

Case~3 uses its assumption also on tables that are not permutations. Cases~1 and~2 need no such assumption, since Alice's memory and the keys are classical on every table.